\pdfoutput=1
\documentclass[10pt,conference,letterpaper]{IEEEtran}
\usepackage[T1]{fontenc}
\usepackage{amsmath,amssymb,amsfonts}
\usepackage{amsthm}
\usepackage{algorithmic,algorithm}
\usepackage{graphicx}
\usepackage{booktabs,tabularx,array,multirow,makecell}
\usepackage{xcolor}
\usepackage{cite}
\usepackage[hidelinks]{hyperref}
\usepackage{bm}
\usepackage{tikz}
\usetikzlibrary{arrows.meta,positioning,shapes.geometric,fit,calc,backgrounds}
\usepackage{subcaption}
\everydisplay\expandafter{\the\everydisplay\small}
\newtheorem{definition}{Definition}
\newtheorem{assumption}{Assumption}
\newtheorem{proposition}{Proposition}
\newtheorem{lemma}{Lemma}
\newtheorem{theorem}{Theorem}

\newcolumntype{L}{>{\raggedright\arraybackslash}X}
\newcolumntype{C}{>{\centering\arraybackslash}X}

\newcommand{\Fth}{F_{\mathrm{th}}}
\newcommand{\wth}{w_{\mathrm{th}}}
\newcommand{\vstat}{v_{\mathrm{stat}}}
\newcommand{\vpost}{v_{\mathrm{post}}}
\newcommand{\vbar}{\bar{v}}
\newcommand{\ccrit}{c_{\mathrm{crit}}}
\newcommand{\qmax}{q_{\max}}
\newcommand{\qs}{q_{\mathrm{s}}}
\newcommand{\Adet}{A_{\mathrm{det}}}
\newcommand{\fD}{f_{\mathrm{D}}}
\newcommand{\Ncert}{N_{\mathrm{cert}}}
\newcommand{\Nbe}{N_{\mathrm{be}}}
\newcommand{\Nviol}{N_{\mathrm{viol}}}
\newcommand{\lamv}{\lambda_{\mathrm{v}}}

\makeatletter
\def\ps@IEEEtitlepagestyle{%
  \def\@oddhead{}\def\@evenhead{}%
  \def\@oddfoot{\parbox[b]{\textwidth}{\scriptsize \textbf{This paper has been accepted for publication in the Proceedings of IEEE INFOCOM 2027, Honolulu, HI, USA, May 24--27, 2027.}\\ \copyright~2027 IEEE. Personal use of this material is permitted. Permission from IEEE must be obtained for all other uses, in any current or future media, including reprinting/republishing this material for advertising or promotional purposes, creating new collective works, for resale or redistribution to servers or lists, or reuse of any copyrighted component of this work in other works.}}%
  \def\@evenfoot{}}
\makeatother

\begin{document}

\title{To Probe or To Serve: Online Monitoring--Service\\Control in Quantum Networks}

\author{\IEEEauthorblockN{Jiachen Shen}
\IEEEauthorblockA{University of Houston\\
Houston, TX, USA\\
jshen28@cougarnet.uh.edu}
\and
\IEEEauthorblockN{Hui Zhong}
\IEEEauthorblockA{Miami University\\
Oxford, OH, USA\\
zhongh7@miamioh.edu}}

\maketitle

\begin{abstract}
Entanglement is a quantum network's commodity, yet the fidelity that prices it cannot be read without destroying it: learning costs pairs, and pairs sold teach the operator nothing. Deployed links drift over sub-second to day timescales, so every estimate expires, yet testbeds use fixed fractions or thresholds that ignore it. We formalize probing and serving as competitors for the same pairs: control of a state observable only by destroying it. For a single link the exact periodic-Kalman cost yields a matching law: at a positive pair opportunity cost, the best \emph{periodic} probing intensity scales, to leading order, as the cube root of the drift rate, not the renewal square root, because accumulated information substitutes for probes. Closed forms give a never-probe regime and a drift speed limit. Across the network, end-to-end probes are asymptotically less variance-efficient than split link probes, and a scalar-budget variant of the DR-submodular log-determinant selection admits a constant factor. The controller we deploy is pathwise budget-feasible. In drift-anchored simulation, fixed heuristics decay to the never-probe floor while PROSE keeps a 19.6\% advantage at the fastest drift; under binding contention at \(q=10^{-6}\), its link variant holds 16–20\% above that floor, where a reserve-and-trigger heuristic holds 1.2\%.\end{abstract}


\section{Introduction}\label{sec:introduction}

\subsection{Motivation and Challenges}\label{subsec:motivation}

Quantum networks distribute entangled pairs between end nodes for quantum key distribution, distributed quantum computing, and networked sensing~\cite{wehner2018quantum}. The pairs themselves are the commodity: a request is served by consuming one end-to-end entangled pair, and service contracts increasingly specify a minimum fidelity, since a pair below threshold is useless or harmful to the application. Early metropolitan deployments already run entanglement services over installed fiber for weeks~\cite{craddock2024gotham}, with campus-scale multi-user operation following~\cite{islam2025arqnet}.

Classical network operators monitor what they sell almost for free: headers and counters ride along with traffic, and every delivered packet is itself evidence of link health. Quantum networks invert this relationship twice. First, fidelity is destructively observable: no-cloning and the information--disturbance tradeoff forbid reading an unknown entangled state without degrading it, so any measurement that extracts fidelity information consumes the pair, and a pair delivered to a user yields the operator no fidelity feedback. Second, the relevant quality drifts, over timescales from below one second on highway-adjacent fiber to hours and days on buried metropolitan spans~\cite{ding2017polarization,agnesi2024infield}, with entangled-state phase drift in nitrogen-vacancy nodes~\cite{pompili2021multinode} and gate-error drift in trapped-ion processors~\cite{proctor2020drift} on comparable clocks. Every fidelity estimate therefore expires, and the only way to refresh one consumes the inventory being sold.

The operator consequently faces a recurring decision in every time slot: how many pairs, on which links or end-to-end paths, to sacrifice for knowledge of the network state, with the remainder committed to service. Probe too little and admission control runs on stale estimates: either certified commitments are violated or traffic is defensively downgraded to best effort. Probe too much and the inventory that earns revenue is burned for telemetry. Practitioners already manage this tradeoff with hard-coded rules: test rounds at a fixed fraction of generated pairs~\cite{dahlberg2019link}, fringe-visibility measurement on a fixed hourly period with threshold recalibration~\cite{islam2025arqnet}, and a quarter of wall-clock time---twenty of every eighty minutes---spent on calibration in the first network-stack demonstration~\cite{pompili2021multinode}. The tradeoff exists in the field; a theory of it does not.

Two features make the problem resist classical treatments. \textit{1) The probe and the product are the same inventory.} Cognitive-radio sensing spends time, not spectrum~\cite{liang2008sensing}; age-of-information sampling spends energy or bandwidth decoupled from the monitored object~\cite{sun2017update}; sensor-scheduling costs are exogenous fees~\cite{sinopoli2004kalman}. Here every observation destroys a salable unit, so monitoring is priced in units of the product, and demand sets that price, not a fee schedule. \textit{2) Service generates no feedback.} In online-learning quantum routing the served unit reveals success or failure~\cite{huang2024neural}, and in classical one-sided-feedback models the consumed item reveals its label~\cite{helmbold2000apple}. Fidelity reverses this wherever endpoint outcomes stay with the user: the pairs that earn revenue are the ones that teach the operator nothing, so exploration cannot be amortized into exploitation.

This paper asks at what rate, and through which portfolio of link and end-to-end measurements, an operator should destroy inventory to track a state observable in no other way, and when not looking is optimal.

\subsection{Related Work}\label{subsec:related}

\textit{1) Fidelity-aware and online-learning routing.}
A large body of routing work assumes link or path fidelities are known to the controller~\cite{zhao2022e2e}. Recent work removes this assumption in two ways. Grey-box path selection measures end-to-end fidelity through an in-band mechanism activated periodically on unused resources~\cite{kumar2025routing}; the mechanism is left as a free background process with no budget and no drift model. Benchmarking-based online learning is more explicit about cost: quantum BGP minimizes the pairs consumed while identifying high-fidelity inter-domain paths~\cite{liu2024qbgp}, best-path identification exploits the path--link structure with unit-cost link and length-priced path queries~\cite{wang2025bequp}, and distribution-free variants drop assumptions on the fidelity population~\cite{fortuna2025}. All price measurement as the terminating sample complexity of identifying \emph{fixed} parameters: noise is assumed time-invariant, the algorithms stop at a confidence level, and probing never competes with service in the objective. Under drift identification never terminates, and tracking, staleness and the opportunity cost of every probe become the problem. Adjacent resource-control problems in distributed quantum computing optimize entanglement communication cost~\cite{zhong2025uniq} or computation privacy~\cite{zhong2024dpdqc} while treating link fidelity as given; the monitor-versus-serve tradeoff under destructive observation is orthogonal to both.

\textit{2) Monitoring as a priced primitive.}
Quantum network tomography estimates link parameters from end-to-end measurements with explicit probe counts, offline and for static parameters~\cite{deandrade2024qnt}, and direct fidelity estimation~\cite{flammia2011dfe} prices a single estimate in destroyed copies at fixed accuracy. Closest in mechanism, QPing builds an active connectivity probe that consumes entanglement and bounds overhead by sequential hypothesis testing~\cite{miguelramiro2025qping}; it asks whether a pair can be established, not at what rate a drifting fidelity should be re-measured against competing service. All are primitives beneath the question here: none decides \emph{when} an estimate is worth the copies as the state drifts and demand competes. Drift itself is tracked at the device level~\cite{proctor2020drift} and managed in testbeds by periodic recalibration~\cite{islam2025arqnet,pompili2021multinode}. Where service is already encoded, telemetry comes free: SCOPE reconstructs a network error map from the parity-check syndromes a QEC decoder emits during live service~\cite{fan2026scope}. This paper is complementary to that regime. Its product is physical entangled pairs, the endpoint outcome stays with the user and the operator sees no syndrome; where such telemetry exists it is an extra free signal and lowers the destructive sampling rate priced below. Two recent lines schedule against degrading quality without measuring it destructively: calibration scheduling assigns activation and downtime on repeater chains against an age-dependent decay~\cite{kumar2026calibration}, and fidelity-age scheduling prices staleness of the last usable pair~\cite{ercetin2026fidelityage}. Both spend a resource the operator is not selling, downtime or schedule slots, against a state that decays on a known clock. Here the state is latent, legible only by destroying inventory, and that inventory is the product.

\textit{3) Classical sensing--control tradeoffs.}
Sensing--throughput tradeoffs in cognitive radio optimize a time split under stationary statistics with acknowledgment feedback~\cite{liang2008sensing}; age-of-information theory prices sampling in energy or channel use, decoupled from the monitored object~\cite{sun2017update}; Kalman scheduling with intermittent or costly observations treats measurement loss as exogenous and its price as a fee~\cite{sinopoli2004kalman,leny2011scheduling}. Apple tasting~\cite{helmbold2000apple} and hidden-state restless bandits tie feedback to the consumed unit, the mirror image of feedback-free service, and acceptance sampling destroys product only to certify static lots. We are aware of no prior formulation in which a stochastic quality state is observable only by destructively consuming the same inventory that feedback-free service sells; the quantum network makes that the operator's standing decision.

\subsection{Our Contributions}\label{subsec:contributions}

We propose PROSE (PRobe-Or-SErve), an online controller that treats monitoring as consumption. PROSE reads herald counts as a free coarse signal and destructive sampling as the costly precise one. A calibrated Ornstein--Uhlenbeck model and a Kalman bank track log-domain link quality. Each slot, the controller divides generated pairs between probing and certified or best-effort service. The main contributions are as follows.

\begin{itemize}
\item We formulate probe-versus-serve competition as online control of a drifting state observable only by consuming the inventory feedback-free service sells. It prices probing in the commodity itself, inherits network tomography's linear observation structure in the log domain, and reduces deployed testbed practice to fixed points in its policy space.
\item We derive the structure of probing at both scales, the unconstrained laws reproducing their exact recursions to within $1.1\%$ over their stated regimes. For periodic probing in the random-walk regime, one link has a cube-root matching law $\rho^\star=(\lambda\sigma/2c)^{2/3}q^{1/3}$, and further closed forms give the never-probe boundary and, to leading order, the drift speed limit. At network scale link probing wins on variance per pair, while end-to-end rows identify swap factors. The log-determinant utility is DR-submodular within a slot, and a scalar-budget variant of the selection admits a constant factor. The deployed controller is pathwise budget-feasible; Theorem~\ref{thm:dpp} bounds the surrogate for any per-slot selector of ratio $\gamma$, and exhaustive small instances put the deployed selector's $\gamma$ at $0.996$ mean and $0.85$ minimum over $400$ solved cases, unchanged at the prices the live queue charges.
\item We evaluate against eleven baselines, among them the fixed-fraction, periodic and threshold-triggered rules of deployed testbeds, under drift anchored to published field measurements by order-of-magnitude mapping. Fixed heuristics end at or below the never-probe floor as drift accelerates, an unpriced state-aware trigger collapses at fast drift, and PROSE retains a $19.6\%$ advantage there, its link variant $37.8\%$ at $50$-node Waxman scale. Sweeping offered load to capacity, where a probe costs a sale, not a spare, is what separates pricing from a reserve-and-trigger heuristic: at $q=10^{-6}$ PROSE-link clears the floor by $16$--$20\%$ there, against $1.2\%$ or less for that heuristic.
\end{itemize}

\section{System Model}\label{sec:model}

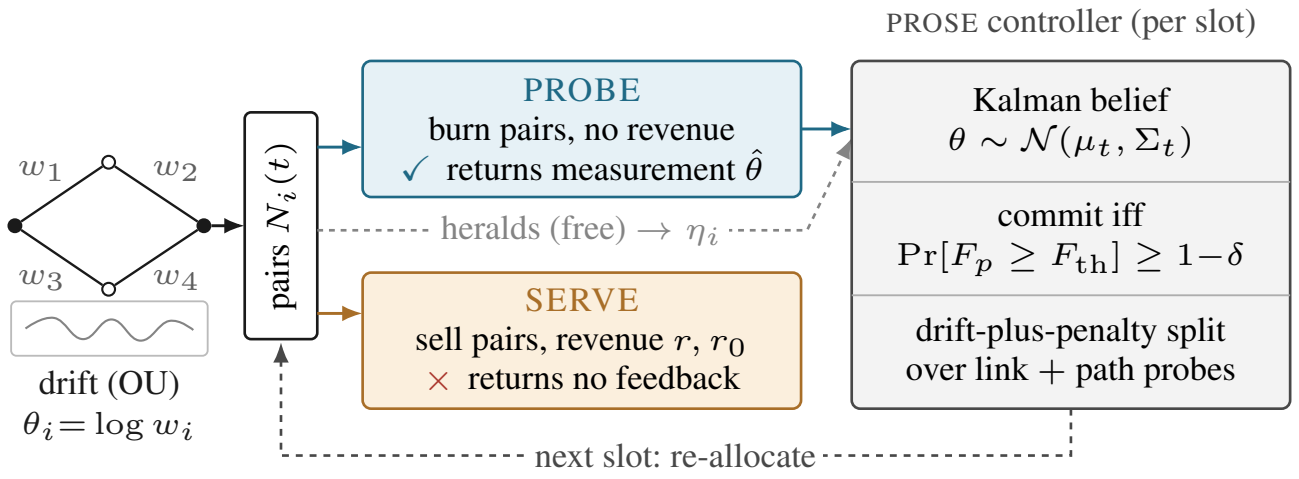
\begin{figure}[t]
\centering
\definecolor{cInk}{RGB}{26,26,26}
\definecolor{cGrey}{RGB}{132,132,132}
\definecolor{cPr}{RGB}{31,105,133}
\definecolor{cPrF}{RGB}{230,241,246}
\definecolor{cSv}{RGB}{168,110,40}
\definecolor{cSvF}{RGB}{251,239,221}
\definecolor{cCt}{RGB}{72,72,72}
\definecolor{cCtF}{RGB}{243,243,243}
\definecolor{cX}{RGB}{170,55,45}
\begin{tikzpicture}[x=1cm,y=1cm,
  >={Latex[length=1.35mm,width=1.05mm]},
  ft/.style={font=\fontsize{6.5}{7.4}\selectfont},
  card/.style={draw,line width=0.5pt,rounded corners=1.6pt,align=center,
               inner xsep=2pt,inner ysep=2pt,minimum width=29mm,minimum height=9mm,
               font=\fontsize{6.5}{7.4}\selectfont},
  nd/.style={circle,draw=cInk,fill=white,line width=0.4pt,inner sep=0pt,minimum size=2.4pt},
  ar/.style={->,line width=0.55pt}]
  \node[nd,fill=cInk] (s) at (0.10, 0.06) {};
  \node[nd]           (u) at (0.72, 0.48) {};
  \node[nd,fill=cInk] (t) at (1.35, 0.06) {};
  \node[nd]           (d) at (0.72,-0.36) {};
  \draw[cInk,line width=0.45pt] (s)--(u)--(t)--(d)--(s);
  \node[ft,cInk!70] at (0.28, 0.42) {$w_1$};
  \node[ft,cInk!70] at (1.17, 0.42) {$w_2$};
  \node[ft,cInk!70] at (0.28,-0.30) {$w_3$};
  \node[ft,cInk!70] at (1.17,-0.30) {$w_4$};
  \node[draw=cGrey!55,fill=white,line width=0.35pt,rounded corners=1pt,
        minimum width=13mm,minimum height=3.6mm,inner sep=0pt] at (0.725,-0.62) {};
  \draw[cGrey,line width=0.4pt] plot[smooth,tension=0.75] coordinates
    {(0.17,-0.62) (0.36,-0.55) (0.55,-0.69) (0.74,-0.56) (0.93,-0.70) (1.12,-0.57) (1.28,-0.63)};
  \node[ft,align=center,cInk] at (0.725,-1.13) {drift (OU)\\$\theta_i{=}\log w_i$};
  \draw[ar,cInk] (1.40,0.06) -- (1.62,0.06);
  \node[draw=cInk,fill=white,line width=0.5pt,rounded corners=1.2pt,rotate=90,
        minimum width=15mm,minimum height=4.8mm,inner sep=1pt,
        font=\fontsize{6.5}{7.4}\selectfont] at (1.86,0.06) {pairs $N_i(t)$};
  \node[card,draw=cPr,fill=cPrF] (probe) at (3.85, 0.70)
    {{\fontsize{8}{9}\selectfont\textcolor{cPr}{\textsc{probe}}}\\
     burn pairs, no revenue\\
     \textcolor{cPr}{$\checkmark$}\, returns measurement $\hat\theta$};
  \node[card,draw=cSv,fill=cSvF] (serve) at (3.85,-0.70)
    {{\fontsize{8}{9}\selectfont\textcolor{cSv}{\textsc{serve}}}\\
     sell pairs, revenue $r,r_0$\\
     \textcolor{cX}{$\times$}\, returns no feedback};
  \draw[ar,cPr] (2.10, 0.58) -- (2.40, 0.58);
  \draw[ar,cSv] (2.10,-0.52) -- (2.40,-0.52);
  \draw[->,dashed,dash pattern=on 1.1pt off 1.1pt,cGrey,line width=0.5pt]
    (2.10,0.03) -- (5.34,0.03) -- (5.635,0.64);
  \node[ft,cGrey,fill=white,inner sep=1.2pt] at (3.85,0.03) {heralds (free) $\to\eta_i$};
  \node[draw=cCt,fill=cCtF,line width=0.5pt,rounded corners=1.6pt,
        minimum width=29mm,minimum height=23mm] at (7.085,0) {};
  \draw[cCt!45,line width=0.35pt] (5.635, 0.35) -- (8.535, 0.35);
  \draw[cCt!45,line width=0.35pt] (5.635,-0.40) -- (8.535,-0.40);
  \node[ft,align=center] at (7.085, 0.74) {Kalman belief\\$\theta\sim\mathcal N(\mu_t,\Sigma_t)$};
  \node[ft,align=center] at (7.085,-0.03) {commit iff\\$\Pr[F_p\ge\Fth]\ge1{-}\delta$};
  \node[ft,align=center] at (7.085,-0.78) {drift-plus-penalty split\\over link $+$ path probes};
  \node[ft,cCt,anchor=south] at (7.085,1.17) {\textsc{prose} controller (per slot)};
  \draw[ar,cPr] (5.30,0.70) -- (5.635,0.70);
  \draw[->,dashed,dash pattern=on 1.3pt off 1.3pt,cCt,line width=0.5pt]
    (7.085,-1.15) -- (7.085,-1.46) -- (1.86,-1.46) -- (1.86,-0.71);
  \node[ft,cCt,fill=white,inner sep=1.2pt] at (4.47,-1.46) {next slot: re-allocate};
\end{tikzpicture}
\caption{The PROSE model and per-slot loop. Each slot's generated pairs are the
contested resource: pairs burned on the probe portfolio return a measurement of
$\theta$ and are destroyed, pairs sold as service return revenue but \emph{no}
feedback ($\times$), and the free herald channel (dashed) carries loss only.}
\label{fig:arch}
\vspace{-4.5mm}
\end{figure}

\subsection{Network, Drift, and Inventory}\label{subsec:net}
Fig.~\ref{fig:arch} summarizes the model and the slot loop. A quantum network is a graph $G=(V,E)$ with $|E|=L$ links in discrete slots $t=1,2,\dots$ Each link $i$ holds a quasi-static loss-type efficiency $\eta_i$ and a quality-type Werner parameter $w_i(t)\in(0,1]$, and generates $N_i(t)\sim\mathrm{Binomial}(n_{\mathrm{att}},\eta_i)$ heralded raw pairs per slot. Every generated pair is allocated within the slot to one use: link probe, end-to-end probe, certified or best-effort service, or discard.
Each pair on link $i$ is a Werner state $\rho_w=w\,|\Phi^+\rangle\langle\Phi^+|+(1-w)\,\mathbb{I}/4$ with fidelity $F=(3w+1)/4$.
\begin{assumption}[Werner residuals]\label{ass:werner}
Coherent (unitary) error components are absorbed by standard compensation once estimated, and the residual is twirled to Werner form, which preserves fidelity; the depolarizing channel is the pessimistic composition case.
\end{assumption}
Under swapping with ideal Bell measurements Werner parameters multiply (imperfect swaps add factors handled in Proposition~\ref{prop:ident}), so for a path $p$ of hop count $h_p$ and incidence row $R_p\in\{0,1\}^{L}$,
\begin{equation}\label{eq:loglinear}
S_p \;=\; \textstyle\sum_{i\in p}\theta_i \;=\; R_p\,\theta,\qquad \theta_i=\log w_i ,
\end{equation}
the log-domain path quality is linear in link parameters: the observation structure of network tomography~\cite{ma2014monitor,deandrade2024qnt}, here placed under drift. Quality drifts as a clipped Ornstein--Uhlenbeck (OU) process,
\begin{equation}\label{eq:ou}
\theta_i(t{+}1)=(1-\kappa)\,\theta_i(t)+\kappa\,\bar\theta_i+\xi_i(t),\qquad \xi_i\sim\mathcal N(0,q),
\end{equation}
where $a=(1-\kappa)^2$ and $\vstat=q/(1-a)$ denote the per-slot contraction and stationary variance and $\bar w=e^{\bar\theta}$ the nominal operating point; we require $\bar\theta_i+4\sqrt{\vstat}<0$ so the $w\le1$ clip is inactive. The drift intensity $q$ is the central exogenous parameter; Section~\ref{sec:eval} calibrates $(\kappa,q)$ to published field measurements.

\subsection{Two-Tier Observations}\label{subsec:obs}
\begin{definition}[Two-tier observation model]\label{def:twotier}
Tier 1 (free, coarse): herald counts $N_i(t)$ observed every slot, informative about $\eta_i$ and, through an optional correlation $\varrho\ge0$ between the $\eta$- and $w$-innovations, weakly about $w_i$. Tier 2 (costly, fine): destructive pair sampling (local Pauli correlators in practice; joint Bell-basis sampling as the ideal), the only observation channel for $w_i$; its cost is pairs.
\end{definition}
Tier 1 is the operator-visible free signal in the pre-QEC, multi-tenant setting modelled here, and carries loss, not quality: herald rates identify $\eta$ ($\varrho$ captures couplings that do leak quality), pilot tones track birefringence, not memory or detector drift, and user-side error rates are private. Encoded service exposes decoder syndromes instead~\cite{fan2026scope}, entering this model as a richer Tier 1. Section~\ref{sec:eval} grants a baseline this feedback and it does not close the gap.

A link probe of $m$ pairs is measured out destructively. With both ends measuring random local Pauli bases, as in the test rounds of~\cite{dahlberg2019link}, the three-correlator estimator yields $\hat w$ with $\operatorname{Var}(\hat w)=(1-w^2)/m$; a joint Bell-basis measurement, available where the qubits are co-located, attains the optimum $\Pr[\Phi^+]=F=(1+3w)/4$, $\hat w=(4\hat F-1)/3$, $\hat\theta=\log\hat w$.
\begin{lemma}[Estimator variance]\label{lem:variance}
The Bell-sampling estimator satisfies $\operatorname{Var}(\hat\theta)=\big(\sigma^2(w)/m\big)\,(1+O(1/m))$ (delta method) with
\begin{equation}\label{eq:sigma}
\sigma^2(w)=\frac{(1+3w)(1-w)}{3w^2}=G(u)\big|_{u=-\log w},
\end{equation}
where $G(u)=(e^{2u}+2e^{u}-3)/3$ is convex with $G(0)=0$ and equals the $m$-sample Cram\'er--Rao bound for $\theta$. The local-correlator estimator gives $G_c(u)=e^{2u}-1$ with the same two properties, so every result below holds for both; we write $G$ throughout, with constants shifting between families.
\end{lemma}
\begin{proof}
$\hat F$ is binomial with $\operatorname{Var}(\hat F)=F(1-F)/m$; the delta method through $\theta=\log\tfrac{4\hat F-1}{3}$, with $d\theta/dF=4/(3w)$, gives $\sigma^2(w)/m$, which equals the inverse Fisher information. Substituting $w=e^{-u}$ yields $G$, with $G''>0$ and $G(0)=0$; the correlator case follows from $\operatorname{Var}(\hat w)=(1-w^2)/m$.
\end{proof}
Validity requires batches $m\gtrsim20$--$50$; at smaller $m$, $\hat w\le0$ has positive probability and estimates go through the direct binomial test of Section~\ref{subsec:inversion}. Theorem~\ref{thm:inversion} needs only these two properties, its magnitude depending on the exponential form of $G$. An end-to-end probe of $n$ pairs on path $p$ samples $w_p=\prod_{i\in p}w_i$ and costs $h_p$ link-pairs per delivered sample, inflating to $h_p/\qs^{h_p-1}$ under probabilistic swapping (success $\qs$) with memoryless sequential retries, the no-multiplexing worst case; memory-assisted or multiplexed retry reduces the factor, so the deterministic accounting we use throughout is the conservative comparison. Beliefs are tracked by a joint Kalman filter on $\theta$ with rows $e_i^{\!\top}$ (link probes) and $R_p$ (path probes), measurement-variance labels evaluated at the predicted mean: a label computed from the noisy realization correlates with the noise and biases the posterior, by $\approx0.6$ posterior standard deviations in our runs.

\subsection{Service, Certification, and Objective}\label{subsec:service}
Requests arrive per source--destination pair as Poisson streams, each served request consuming one pair on every link of its path. A request is committed to the \emph{certified} class (revenue $r$) iff the posterior certifies the path,
\begin{equation}\label{eq:certify}
\mu_{S_p}-z_{1-\delta}\,\mathrm{sd}(S_p)\;\ge\;\log \wth,\qquad \wth=\tfrac{4\Fth-1}{3},
\end{equation}
and otherwise to best effort (revenue $r_0<r$, no guarantee), where $\mu_{S_p}$ and $\mathrm{sd}(S_p)$ are the posterior mean and standard deviation of $S_p$, $z_{1-\delta}$ the standard normal quantile, $\Fth$ the contracted fidelity threshold and $\delta$ the certification risk. A certified commitment whose true path fidelity falls below $\Fth$ incurs the penalty $\lamv$. The operator maximizes the long-run average reward
\begin{equation}\label{eq:objective}
\lim_{\mathcal T\to\infty}\frac1{\mathcal T}\sum_{t=1}^{\mathcal T}\;
r\,\Ncert(t)+r_0\,\Nbe(t)-\lamv\,\Nviol(t),
\end{equation}
probing cost appearing implicitly: probed pairs earn nothing. We use both the endogenous form \eqref{eq:objective} (for the economic laws of Section~\ref{sec:single}) and a budgeted variant with time-average probe constraint $\le\bar B$ (for the network controller of Section~\ref{sec:network}).

Fig.~\ref{fig:arch} gives the slot loop, fixed for every policy here: heralds update the loss beliefs, the policy executes a probe portfolio and updates the Kalman beliefs, requests are assigned to candidate paths with inventory and committed by \eqref{eq:certify}, and revenue and violations are accounted. Policies differ only in the portfolio: a fixed test-round fraction~\cite{dahlberg2019link}, a fixed period~\cite{kumar2025routing} and a threshold trigger~\cite{islam2025arqnet} are each a state-blind choice.

\section{The Single Link: the Price of Knowing}\label{sec:single}

We first isolate one link and ask what probing a drifting parameter is worth. Throughout, $\lambda$ is the local sensitivity of expected service loss to posterior variance, $c$ the opportunity cost per probed pair, and $\sigma^2=\sigma^2(\bar w)$ the per-sample estimator variance of Lemma~\ref{lem:variance}. The quadratic loss is a local model of \eqref{eq:objective} at the operating point: the thresholded commitment is discontinuous in the state, but its expectation over the Gaussian posterior is smooth in the belief, with curvature $\lambda$ at the operating point, and Section~\ref{sec:eval} reports each law inside the full discrete-commitment simulator. Both constants read operationally: $\lambda$ is set by the contract (premium $r-r_0$, violation price $\lamv$, traffic at the threshold), and $c$ is the inventory's shadow price, from the full best-effort revenue $r_0$ down to zero when pairs would perish unused. Section~\ref{subsec:contention} measures $c$ directly under load; here we take $(\lambda,c)$ as given. Throughout this section a policy probes $m$ pairs every $T$ slots, and for $\kappa T\ll1$ the random-walk limit ($a\to1$) applies.

\subsection{Exact Periodic Cost and the Matching Law}\label{subsec:matching}

\begin{proposition}[Exact periodic posterior, $\kappa=0$]\label{prop:exact}
The periodic steady state of the scalar Kalman recursion has post-probe variance and within-period average
\begin{align}
\vpost&=\tfrac12\Big({-qT+\sqrt{(qT)^2+4qT\sigma^2/m}}\Big),\label{eq:vpost}\\
\vbar&=\sqrt{qT\sigma^2/m+q^2T^2/4}-q/2.\label{eq:vbar}
\end{align}
\end{proposition}
\begin{proof}
$\vpost$ solves $v=\big((v+qT)^{-1}+m/\sigma^2\big)^{-1}$, a quadratic; the within-period sequence is $\vpost+tq$, and averaging gives \eqref{eq:vbar} after simplification.
\end{proof}

Equation \eqref{eq:vbar} replaces the renewal (``sawtooth'') approximation $\vbar\approx\sigma^2/m+qT/2$, which ignores the information surviving each probe; the error grows with probing intensity, reaching $26.6\times$ at $(q,T,m)=(10^{-6},5,20)$. The exact form reveals that for $qT\ll4\sigma^2/m$ the objective $J(T,m)=\lambda\vbar+cm/T$ depends on $(T,m)$ essentially only through the \emph{intensity} $\rho=m/T$ (distinct from the herald correlation $\varrho$): the optimum is a flat valley.

\begin{theorem}[Cube-root matching law]\label{thm:matching}
For $\kappa=0$ and $qT\ll4\sigma^2/m$, $J\simeq\lambda\sigma\sqrt{q/\rho}+c\rho-\lambda q/2$, minimized at
\begin{equation}\label{eq:law}
\rho^\star=\Big(\frac{\lambda\sigma}{2c}\Big)^{2/3}q^{1/3},
\quad
J^\star=\frac{3}{2^{2/3}}\big(\lambda^2\sigma^2c\,q\big)^{1/3}-\frac{\lambda q}{2}.
\end{equation}
\end{theorem}
\begin{proof}
Under the stated condition, expanding the square root in \eqref{eq:vbar} to first order gives $\vbar=\sigma\sqrt{q/\rho}-q/2+O\!\big(q^{3/2}T\sqrt{\rho}/\sigma\big)$, so $J=\lambda\vbar+c\rho$ depends on $(T,m)$ only through $\rho$. The first-order condition $\tfrac{\lambda\sigma}{2}\sqrt{q}\,\rho^{-3/2}=c$ gives $\rho^\star$; substituting back, $\lambda\sigma\sqrt{q/\rho^\star}+c\rho^\star=(2^{1/3}+2^{-2/3})(\lambda^2\sigma^2cq)^{1/3}$, and $2^{1/3}+2^{-2/3}=3/2^{2/3}$.
\end{proof}
Probing intensity matches the \emph{cube root} of the drift rate, where renewal logic (each probe standing alone, as in economic order quantity) suggests a square root: accumulated filter information partly substitutes for fresh probes and bends the exponent down. A threshold controller inherits it on its target, since rate scales as $q/\vbar$, so matching $\rho^\star$ needs $\vbar\propto q^{1/3}$---where the linear-in-$q$ target a stationary-variance reading invites would probe the fastest-drifting links least. Brute-force optimization of the exact recursion over integer $(T,m)$ grids reproduces the exponent to $0.0\%$ and the constant in $J^\star$ to within $0.7\%$ across two decades of $q$. The Kalman variance is realization-independent, so every causal single-link policy traces some deterministic schedule's variance path.

Two corollaries follow from the same expansion, both confirmed by the same optimization. A cap on batch size binds the batch, not the intensity: the flat valley reroutes through longer periods and the capped exponent stays at $\approx1/3$. Second, if each probing session carries a fixed coordination cost $c_f$, the session \emph{rate} obeys $1/T^\star\propto q^{5/9}$ (slope error $1.1\%$): the naive $\lambda qT/2$ period cost cancels against the fixed-point expansion, and the surviving $q^2T^2/4$ term yields the $5/9$ exponent, not the EOQ value $1/2$.

\subsection{Regime Map}\label{subsec:regimes}

\begin{theorem}[Never-probe boundary and drift speed limit]\label{thm:regimes}
(i) Under OU drift and the Gaussian information approximation, probing is profitable iff
\begin{equation}\label{eq:ccrit}
c\;<\;\ccrit=\frac{\lambda\,\vstat^2}{(1-a)\,(\sigma^2+\vstat)} .
\end{equation}
(ii) (random-walk limit, $\kappa T^\star\ll1$) Let $M=(r-r_0-\lamv\delta)\,\Lambda_{\mathrm{cert}}$ be the certified-class margin per slot at the operating point (certified throughput $\Lambda_{\mathrm{cert}}$; measurable from contract and traffic). Certified service is profitable at some probing rate iff, to leading order,
\begin{equation}\label{eq:qmax}
q\;<\;\qmax=\frac{4M^3}{27\,\lambda^2\sigma^2 c}.
\end{equation}
\end{theorem}
\begin{proof}
(i) A probe of $m$ pairs taken from the stationary prior resets the variance to $v_1(m)=\vstat/(1+\vstat m/\sigma^2)$, and the deficit $\vstat-v(t)$ then decays geometrically with ratio $a$, so one probe buys integrated loss reduction $\lambda(\vstat-v_1(m))/(1-a)$. The gain per pair, $\lambda\vstat^2/[(1-a)(\sigma^2+\vstat m)]$ at integer $m$, decreases in $m$, so probing pays iff the first pair does; setting the $m{=}1$ gain against $c$ gives \eqref{eq:ccrit}. The delta-method estimator of Lemma~\ref{lem:variance} needs $m\gtrsim20$--$50$, so that single-pair evaluation runs on the exact posterior---a Gaussian prior on $\theta$ with the Bell-sampling binomial likelihood, integrated by quadrature, well defined at $m{=}1$. Equation \eqref{eq:ccrit} is checked against that quadrature, not derived from it, within $0.8\%$ on the per-pair value of information at the calibration of Section~\ref{sec:eval}, with the same maximiser $m{=}1$. (ii) Solving $J^\star(q)<M$ from \eqref{eq:law}, dropping the conservative $-\lambda q/2$ term, gives $(3/2^{2/3})^3(\lambda^2\sigma^2cq)<M^3$, which is \eqref{eq:qmax}.
\end{proof}
We verified both boundaries against brute-force optimization of the exact dynamics (four $(\kappa,q)$ settings across two decades of $\kappa$; the $\kappa=0$ forms hold within $1\%$ for $\kappa T^\star\lesssim0.01$). For \eqref{eq:qmax} the expansion is accurate to $0.2\%$ against the exact periodic cost over the integer $(T,m)$ grid, and the dropped $-\lambda q/2$ is worth under $2\%$. For implementable batches $m\ge20$ the exact boundary runs $0.58$ to $0.98$ of \eqref{eq:qmax}, and that batch-constrained boundary is the one we size probes against. The factor $1/(1-a)$ in \eqref{eq:ccrit} is the discounted persistence of information: fast mean reversion destroys probe value twice, by capping $\vstat$ and by shortening the memory of the correction. To leading order in the random-walk regime the boundaries partition the operating range into never-probe, a band where probing sustains certification, and a region beyond $\qmax$ where no probing rate is profitable at the price $c$---a price-dependent \emph{drift speed limit for sellable entanglement}. Perishable slack lowers the effective $c$ and pushes that wall out, keeping the fast-drift column of Table~\ref{tab:main} profitable, and \eqref{eq:qmax} is operationally sharp in the margin: halving it shrinks the tolerable drift eightfold. Section~\ref{sec:eval} shows live policies entering each region.

\section{The Network: Probing Portfolios}\label{sec:network}

At the network level the operator chooses, each slot, a \emph{portfolio} over link probes (row $e_i^{\!\top}$, cost $1$ per sample) and end-to-end probes (row $R_p$, cost $h_p$ per sample), coupled through the log-linear observation model \eqref{eq:loglinear}.

\subsection{What Portfolios Can Learn}\label{subsec:ident}

\begin{proposition}[Identifiability and localization]\label{prop:ident}
(i) The stacked design identifies $\theta$ iff its rows span $\mathbb R^L$; a single-path portfolio is rank one, certifying the sum $S_p$ while localizing nothing. (ii) Under drift, unprobed contrast directions age at $q$ per slot. (iii) With imperfect swapping, $S_p=R_p\theta+\tilde R_p\beta$, where $\beta_v$ is the log quality factor of swap node $v$ and $\tilde R_p$ its incidence row over the $h_p-1$ swaps of $p$. Identifiability of $[\theta;\beta]$ is exactly full column rank of the stacked lifted rows: link rows alone never reach $\beta$, and path rows of a single hop count $h$ leave $d_h=(\bm 1_\theta,-\tfrac{h}{h-1}\bm 1_\beta)$ unobservable.
\end{proposition}
\begin{proof}
(i) The Gaussian information matrix of a portfolio is $\sum_j m_j r_jr_j^{\!\top}/s_j^2$, nonsingular iff the rows span $\mathbb R^L$; a single path contributes the rank-one $R_p^{\!\top}R_p$, whose null space contains every contrast $\theta_i-\theta_j$ with $i,j\in p$. (ii) Kalman prediction adds $q$ per slot to every direction; those outside the row span receive no update. (iii) Link rows $[e_i^{\!\top}\;0]$ have a zero $\beta$ block, so no link-only stack identifies $\beta$. An $h$-hop path adds $h$ to $\bm 1_\theta$ and $h-1$ to $\bm 1_\beta$, so $[R_p\;\tilde R_p]\,d_h=0$ and any single-hop-count design is singular. Mixing hop counts breaks this degeneracy without being automatically sufficient; the criterion is full column rank, which path-only portfolios can meet (on $K_4$, ten paths of mixed hop count give determinant $1$).
\end{proof}
Part (iii) makes end-to-end rows necessary whenever swap factors must be identified, and mixed portfolios necessary when the reachable paths share a hop count. Static best-path identification exploits \eqref{eq:loglinear} with the same cost accounting~\cite{wang2025bequp}; this is its drift counterpart: certification needs sums, recalibration needs contrasts, both age.

\subsection{End-to-End Probes Are Not a Bargain}\label{subsec:inversion}

Intuition from pair counting suggests an $h$-fold advantage for end-to-end probing: one $h$-link sample certifies a whole path sum. The intuition fails once estimator noise is modeled.

\begin{theorem}[Variance inversion]\label{thm:inversion}
Allocate a budget of $B$ link-pairs to estimate $S_p$ on an $h$-hop path with uniform $w$. Optimally split link probing achieves $\operatorname{Var}(\hat S)=h^2\sigma^2(w)/B$; end-to-end probing achieves $h\,\sigma^2(w^h)/B$. Their ratio
\begin{equation}\label{eq:adet}
\Adet(h,w)=\frac{h\,G(u)}{G(hu)}\Big|_{u=-\log w}\;<\;1
\quad\text{for all } w\in(0,1),\ h\ge2.
\end{equation}
With swap losses the ratio further shrinks by $\qs^{h-1}$ (memoryless-retry accounting; the $\qs=1$ case is the conservative comparison).
\end{theorem}
\begin{proof}
By Cauchy--Schwarz, $\min\sum_i\sigma_i^2/m_i$ subject to $\sum_i m_i=B$ is attained at $m_i\propto\sigma_i$ with value $(\sum_i\sigma_i)^2/B$, which is $h^2\sigma^2(w)/B$ in the uniform case; the end-to-end route takes $B/h$ samples of per-sample variance $\sigma^2(w^h)$. Since $G$ is convex with $G(0)=0$, it is superadditive, $G(hu)\ge hG(u)$ with strict inequality for $u>0$ and $h\ge2$, which is \eqref{eq:adet}. Swap losses scale the delivered sample count by $\qs^{h-1}$. Heterogeneous quality changes nothing: $(\sum_i\sqrt{G(u_i)})^2/B\le h\sum_iG(u_i)/B\le hG(\sum_iu_i)/B$ by the same two inequalities, so link probing dominates on every path.
\end{proof}
Composition degrades the measured state strictly faster than pair sharing saves on the log scale, where the Cram\'er--Rao bound \eqref{eq:sigma} blows up at the composed fidelity; the inversion holds for both standard estimator families, and Monte Carlo confirms every grid cell ($\Adet\in[0.50,0.99]$ over $w\in\{0.9,0.95,0.99\}$, $h\le8$). Cost models pricing path measurement linearly in consumed pairs~\cite{wang2025bequp,liu2024qbgp} call it proportionally more expensive; pricing the noise at the composed operating point reverses that. End-to-end probes still belong in the portfolio: they identify swap factors (Proposition~\ref{prop:ident}), they are the only route on hardware measuring at end nodes, and under \emph{severe scarcity} one such sample tests $S_p$ by a valid small-sample binomial test while the link route needs minimum batches on all $h$ links---power to detect $F_p=0.83$ against $\Fth=0.90$ is $0.61$ against $0.04$ at $h=5$, $\alpha=0.1$, $B=5h$.

\subsection{The Portfolio Problem and Its Structure}\label{subsec:portfolio}

Within a slot, with prior information $\Lambda_0=\Sigma_t^{-1}$, a portfolio $\bm m=(m_j)_j$ over probe actions (row $r_j\in\{e_i,R_p\}$, per-sample noise $s_j^2$ at the action's operating point) yields $\Lambda(\bm m)=\Lambda_0+\sum_j m_j r_jr_j^{\!\top}/s_j^2$, with posterior $\Sigma(\bm m)=\Lambda(\bm m)^{-1}$. Two utilities compete: the service-weighted variance reduction $f_A(\bm m)=\operatorname{tr}\!\big(W\Sigma(\bm 0)\big)-\operatorname{tr}\!\big(W\Sigma(\bm m)\big)$, where $W=\sum_p \omega_p R_p^{\!\top}R_p$ aggregates per-path service weights $\omega_p$ (traffic times SLA sensitivity), and the information gain $\fD(\bm m)=\log\det\Lambda(\bm m)-\log\det\Lambda_0$.

\begin{lemma}[Shared-link externality]\label{lem:externality}
With independent link estimates whose variance is measurement-dominated ($\sigma_i^2/m_i$), minimizing $\sum_p \omega_p\operatorname{Var}(\hat S_p)$ over link-probe budgets with $\sum_i m_i=B$ gives
$m_i^\star\propto\sigma_i\sqrt{\sum_{p\ni i}\omega_p}$:
a shared link earns the root of its \emph{aggregated} path weight, which independent per-path budgeting (water-filling) generally fails to realize once paths share links, and can therefore be strictly suboptimal.
\end{lemma}
\begin{proof}
Exchanging sums, the objective is $\sum_i \Omega_i\sigma_i^2/m_i$ with $\Omega_i=\sum_{p\ni i}\omega_p$; Cauchy--Schwarz under the budget constraint is tight at $m_i\propto\sigma_i\sqrt{\Omega_i}$. Per-path budgeting allocates each link from its own path's budget and reproduces the global split only in special cases; disjoint paths are sufficient for that, not necessary, and identical paths carrying identical weights also happen to coincide.
\end{proof}

\begin{proposition}[Submodularity dichotomy]\label{prop:submod}
$\fD$ is monotone and diminishing-returns (DR) submodular on the integer lattice: $\Delta_j\fD(\bm m)=\log(1+r_j^{\!\top}\Sigma(\bm m)r_j/s_j^2)$ is antitone in $\bm m$ by operator antitonicity of the inverse. $f_A$ is monotone but \emph{not} submodular.
\end{proposition}
\begin{proof}
By the matrix determinant lemma, $\Delta_j\fD(\bm m)=\log\!\big(1+r_j^{\!\top}\Sigma(\bm m)r_j/s_j^2\big)>0$, so $\fD$ is strictly monotone. If $\bm m\le\bm m'$ componentwise then $\Lambda(\bm m)\preceq\Lambda(\bm m')$, and operator antitonicity of matrix inversion gives $\Sigma(\bm m)\succeq\Sigma(\bm m')$, hence $\Delta_j\fD(\bm m)\ge\Delta_j\fD(\bm m')$ for every $j$: diminishing returns on the lattice. For $f_A$, a two-link witness suffices: from a near-singular prior on a shared path, probing one link raises the marginal $f_A$-gain of probing its sibling from $\approx0$ to $1.72$ (random instances violate diminishing returns at $12.8$--$20\%$ rates, including unweighted $W=I$); the driver is Lemma~\ref{lem:externality}'s externality acting as complementarity.
\end{proof}
The dichotomy dictates the algorithm: the portfolio objective is $\fD$, whose DR-submodularity survives the reduction to a ground set of action copies where lattice submodularity alone would not, so the set-function results apply. Under a scalar knapsack run to exhaustion, plain cost-benefit greedy has no constant factor while $\max\{\text{greedy},\text{best single}\}$ achieves $(1-1/e)/2$~\cite{khuller1999budgeted,krause2005note} and lattice methods reach $\gamma=1-1/e$~\cite{soma2018lattice}. Algorithm~\ref{alg:prose} uses per-link slack vectors and a gain-floor stopping rule; Theorem~\ref{thm:dpp} measures what it attains.

\subsection{The Online Controller}\label{subsec:dpp}

Across slots, virtual queues price the budget. With probe consumption $P(t)$ and time-average budget $\bar B$,
\begin{equation}\label{eq:queue}
Q(t{+}1)=\max\{\,Q(t)+P(t)-\bar B,\;0\,\},
\end{equation}
and each slot the deployed selector maximizes the queue-penalized \emph{surrogate} $\Phi_t(\bm m)=V\fD(\bm m)-Q(t)P(\bm m)$, with $V>0$ trading surrogate gap against queue size; service is committed afterwards by \eqref{eq:certify} and realized reward is accounted by \eqref{eq:objective}. This is the portfolio problem of Proposition~\ref{prop:submod} with pairs priced at $Q(t)/V$, which is the dual of the probe budget $\bar B$: \eqref{eq:queue} moves on $P(t)-\bar B$ and reads neither revenue nor the requests a probe displaces, so it is a different object from the service opportunity cost $c$ of Section~\ref{sec:single}. The design is two layers. Given a monitoring budget $\bar B$, PROSE allocates it online across link and path probes, pathwise feasible; \eqref{eq:ccrit} and \eqref{eq:qmax} are read by the operator, not by the algorithm: from the certified margin and the price of a pair they say whether $\bar B=0$ is correct and whether a positive budget can pay at all. In the perishable-inventory limit ($Q\equiv0$) the controller probes the slack, which is what our implementation does.

\begin{theorem}[Budget feasibility and surrogate bound]\label{thm:dpp}
Write $U(t)=\fD(\bm m_t)$ for the per-slot \emph{surrogate} value, distinct from the realized reward $R(t)$ of \eqref{eq:objective}. Let $\Gamma$ bound the single-action gain over the reachable belief set, finite because unprobed covariance is bounded, $c_{\min}=\min_j c_j$ and $P_{\max}$ the largest one-slot consumption. (i) From $Q(0)=0$, Algorithm~\ref{alg:prose} holds $Q(t)\le V\Gamma/c_{\min}+P_{\max}$ at every $t$ on every sample path, and in general $Q(t)\le\max\{Q(0),\,V\Gamma/c_{\min}+P_{\max}\}$; it therefore meets the time-average probe budget $\limsup_{\mathcal T}\frac1{\mathcal T}\sum_{t\le\mathcal T}P(t)\le\bar B$ pathwise. (ii) If its per-slot selection $\gamma$-approximates $\max_{\bm m}\{V\fD(\bm m)-Q(t)P(\bm m)\}$ for some $0<\gamma\le1$, then $\liminf_{\mathcal T\to\infty}\frac1{\mathcal T}\sum_{t\le\mathcal T}\mathbb E[U(t)]\ge\gamma\,U_{\mathrm{opt}}-B_0/V$, where $U_{\mathrm{opt}}$ is the best constrained time average of the \emph{same} surrogate over comparators of the following class. Write $x_t=(\mu_t,\Sigma_t,\bm b_t)$ for the \emph{exogenous} pre-decision context, beliefs and realized slack; the queue $Q(t)$ is the controller's own price and stays outside it. A comparator is a stationary randomized kernel $\pi(\cdot\mid x_t)$ picking a portfolio feasible under $\bm b_t$, with randomness independent of the controller's history given $x_t$, spending $\mathbb E[P^\pi(t)\mid x_t]\le\bar B$ at every reachable $x_t$.
\end{theorem}
\begin{proof}[Proof sketch]
(i) A probe enters only while $Vg_j>Q(t)c_j$ and line~11 applies the same test, so $Q(t)\ge V\Gamma/c_{\min}$ forces $P(t)=0$ and the queue strictly decreases above that level; $\sum_{t\le\mathcal T}(P(t)-\bar B)\le Q(\mathcal T)$ gives the time average, with no Slater condition and no comparator. (ii) With $L(t)=\tfrac12Q(t)^2$ the one-slot drift bound gives $\Delta(t)-V\,\mathbb E[U(t)]\le B_0-\gamma V U^\pi(t)+Q(t)\,\mathbb E[\gamma P^\pi(t)-\bar B]$; the per-context budget discharges the last term: $Q(t)$ is history-measurable and the comparator's randomness is independent of it given $x_t$, so $\mathbb E[P^\pi(t)\mid x_t,Q(t)]=\mathbb E[P^\pi(t)\mid x_t]\le\bar B$, the queue-weighted term is non-positive, and telescoping over $\mathcal T$ gives (ii)~\cite{neely2010stochastic}.
\end{proof} Part (i) gives pathwise budget feasibility outright, part (ii) the surrogate bound under its stated hypothesis. Over $400$ random instances ($L=4$, budgets in $[4,8]$), against the exhaustive integer-lattice optimum of the same priced objective and with the gain floor active, the selector averages $0.996$ with a minimum of $0.85$ (artifact: full protocol). Both hold at the prices the queue charges itself: drawing $Q(t)/V$ from the budgeted trajectories, the ratio is flat up to the median price ($0.9963$ mean, $0.849$ minimum), and above it the priced optimum is the empty portfolio on all $400$ instances, which the price test and the floor also return. Loop and safeguard gate on one rule, which is why line~11 both maximizes $\Phi$ and respects the floor: a single action ranked by bare $\fD$ would reinstate a probe the queue price had just rejected, and would fire from an empty portfolio whatever the floor said, since any gain beats $\fD(\varnothing)=0$. In the perishable limit $Q\equiv0$ and the floor stops the loop. Proposition~\ref{prop:submod} certifies the budgeted form run to exhaustion, and the queue-penalized objective is a difference of submodular and modular functions, quantified directly by that exhaustive comparison.

\begin{algorithm}[t]
\caption{PROSE per-slot control (slot $t$)}
\label{alg:prose}
\begin{algorithmic}[1]
\REQUIRE belief $(\mu,\Sigma)$; queue $Q$ ($Q(0)=0$); heralds $N_i(t)$; demand rates $\hat d_i$; reserve risk $\epsilon$ ($0.05$); gain floor $g_{\min}$ ($0.05$); actions $\mathcal A=\{(\text{link }i,m)\}\cup\{(\text{path }p,n)\}$ with distinguishable copies, rows $r_j$, noises $s_j^2$, costs $c_j$; portfolio $\mathcal P$ a multiset over copies
\STATE $(\mu,\Sigma)\leftarrow\textsc{KalmanPredict}(\mu,\Sigma;\kappa,\bar\theta,q)$; update $\eta$-beliefs with $N_i(t)$
\STATE $b_i\leftarrow\max\{0,\;N_i(t)-F^{-1}_{\mathrm{Pois}(\hat d_i)}(1{-}\epsilon)\}$ for all $i$ \COMMENT{slack above the $1{-}\epsilon$ demand quantile}
\STATE $\mathcal P\leftarrow\varnothing$; \ $\Sigma'\leftarrow\Sigma$
\WHILE{some $j\in\mathcal A$ fits within the residual slack $b$}
  \STATE $j^\star\leftarrow\arg\max_{j\,\mathrm{feasible}}\,g_j/c_j$, where $g_j=\log\!\big(1+r_j^{\!\top}\Sigma' r_j/s_j^2\big)$
  \IF{$g_{j^\star}\le\max\{g_{\min},\;Q\,c_{j^\star}/V\}$} \STATE \textbf{break} \COMMENT{floor or queue price binds} \ENDIF
  \STATE $\mathcal P\leftarrow\mathcal P\uplus\{j^\star\}$ \COMMENT{multiset sum: repeats allowed while slack lasts}; \ $\Sigma'\leftarrow\Sigma'-\frac{\Sigma' r_{j^\star}r_{j^\star}^{\!\top}\Sigma'}{s_{j^\star}^2+r_{j^\star}^{\!\top}\Sigma' r_{j^\star}}$; \ deduct $j^\star$'s per-link pair usage from $b$
\ENDWHILE
\STATE $\mathcal J_0\leftarrow\{j:\ j\text{ fits }b^{(0)},\ g_j^{(0)}>g_{\min}\}$, with $g_j^{(0)}=\fD(\{j\};\Sigma^{(0)})$ scored on the \emph{original} slack and prior \COMMENT{a replacement for the whole portfolio must be scored before the loop spent the slack}
\IF{$\mathcal J_0\neq\varnothing$} \STATE $j^\dagger\leftarrow\arg\max_{j\in\mathcal J_0}\Phi(\{j\})$, where $\Phi(\mathcal S)=V\fD(\mathcal S)-Q\sum_{j\in\mathcal S}c_j$;\ \ \textbf{if} $\Phi(\{j^\dagger\})>\max\{0,\Phi(\mathcal P)\}$ \textbf{then} $\mathcal P\leftarrow\{j^\dagger\}$ \COMMENT{best-single safeguard (Prop.~\ref{prop:submod})} \ENDIF
\FORALL{$j\in\mathcal P$}
  \STATE execute probe $j$ (destroy pairs); Kalman-update $(\mu,\Sigma)$ with variance labels at predicted means
\ENDFOR
\STATE commit arrivals by rule \eqref{eq:certify}; account reward \eqref{eq:objective}
\STATE $P(t)\leftarrow\sum_{j\in\mathcal P}c_j$; \ $Q\leftarrow\max\{Q+P(t)-\bar B,\,0\}$ per \eqref{eq:queue}
\end{algorithmic}
\end{algorithm}

\section{Evaluation}\label{sec:eval}

\subsection{Setup, Calibration, and Baselines}\label{subsec:setup}
\begin{figure}[t]
\centering
\includegraphics[width=\columnwidth]{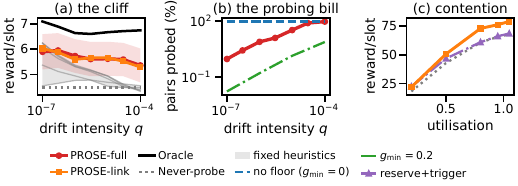}
\caption{$20$ seeds. Panels (a,b) hold utilisation at the default $0.05$ and sweep $q$; (c) holds $q=10^{-6}$ and sweeps utilisation. (a) Reward against drift; grey band spans the five fixed heuristics, red band PROSE-full's $95\%$ CI. (b) Pairs probed: at $g_{\min}=0$ the controller spends everything at every drift rate. (c) PROSE-link, the reserve-plus-trigger rung and the floor, which separate only once probes displace sales.}
\label{fig:cliff}
\vspace{-4mm}
\end{figure}

We built a discrete-time simulator for the model of Section~\ref{sec:model} (grid and Waxman topologies, $k$-shortest candidate paths, joint Kalman bank), validated against \eqref{eq:sigma}, OU stationarity, nominal interval coverage and the product law (artifact). Unless noted, results use a $3{\times}3$ grid, three source--destination pairs with two candidate paths each, Poisson arrivals of rate $3$, $n_{\mathrm{att}}=100$ attempts per link-slot ($\eta=0.5$), $\Fth=0.78$, $\delta=0.05$, $(r,r_0,\lamv)=(1,0.3,2)$, $3000$ slots ($300$ warm-up) and $20$-seed mean $\pm95\%$ CI over fixed seeds, links starting at $\bar w=e^{-0.15}=0.861$ ($\bar F=0.896$) with belief $\mu_0=\bar\theta$, $\Sigma_0=10^{-2}I$. Utilisation is network-wide, $n_{\mathrm{sd}}\lambda\bar h/(Ln_{\mathrm{att}}\eta)$ at mean path hops $\bar h$: the default demands $30$ of $600$ pairs per slot, utilisation $0.05$, in the perishable limit ($Q\equiv0$, slack-priced probing); Section~\ref{subsec:contention} sweeps it to $1.05$. Experiments run single-threaded in Python~3.11 on an Intel Core i9-13900K; the released artifact contains the simulator, policies, configurations and table-generation script. Every knob holds one value throughout, swept one-at-a-time against the controller that reads it, for a widest reward excursion of $5.4\%$. A demand quantile beats a mean multiple by $+0.37$ paired at fast drift, so Algorithm~\ref{alg:prose} reserves that way. Removing the gain floor raises reward at every $q$, since a displaced perishable pair costs nothing, but flattens the probing bill to $0.93$ at every drift rate (Fig.~\ref{fig:cliff}(b)); the shipped floor is where the bill varies most.

\emph{Drift calibration.} We translated field measurements into OU ranges by order-of-magnitude conversion at one-second slots (OU surrogates sinusoidal, jump and angle-diffusion drift, tested in Section~\ref{subsec:f5}). Nitrogen-vacancy phase drift of $10^\circ$/h~\cite{pompili2021multinode} and trapped-ion bands~\cite{proctor2020drift} sit at the slow end; buried metropolitan fiber drifts over minutes to hours while highway-adjacent spans reach a $1\%$ error in $0.17$--$0.95$\,s~\cite{ding2017polarization}, and $23\,$mrad/s free-running drift~\cite{agnesi2024infield} with $\sim$20\,s compensation cycles~\cite{craddock2024gotham} anchors the fast end. Our sweeps span $q\in[10^{-7},10^{-4}]$ per slot at constant wander amplitude ($\kappa=q/(2\vstat)$, $\vstat=10^{-3}$), bracketed by those anchors and read as uncompensated drift, since compensated drift is absorbed by Tier~1. Every claim below spans all three decades.

\emph{Baselines (eleven).} \textsf{Oracle} (knows $w_i(t)$); \textsf{Never-probe} (stationary beliefs, best effort); \textsf{Periodic}~\cite{kumar2025routing}-style uniform sampling ($T{=}20$, $m{=}60$); \textsf{Calibrated-periodic}, the matching law \eqref{eq:law} as a schedule; \textsf{Var-trigger}, the unpriced state-aware rule with a grid-tuned threshold and no reserve; \textsf{Threshold} recalibration~\cite{islam2025arqnet}; \textsf{Fixed-fraction} test rounds~\cite{dahlberg2019link}; \textsf{Traffic-proportional} budget split; \textsf{CR-epochs}~\cite{liang2008sensing}; \textsf{Herald-only} (Tier-1 only); and \textsf{Granted-feedback}. \textsf{PROSE-link} probes links at the matching-law intensity; \textsf{PROSE-full} runs Algorithm~\ref{alg:prose}.

\subsection{The Cliff}\label{subsec:cliff}
\begin{table*}[t]
\centering
\caption{Results at the \emph{nonbinding} default workload (utilisation $0.05$), $20$ seeds: reward (mean\,$\pm$\,95\% CI) and violations per slot, on the grid at three drift rates and on Waxman-50 (dashes: grid-only baselines). Bold: best non-oracle reward per group. The reserve-plus-trigger rung takes slow, mid and Waxman here, because at this workload a probe displaces a pair that would have expired; the pricing components separate once it does not (Fig.~\ref{fig:cliff}(c), Section~\ref{subsec:contention}). Significance statements use paired per-seed differences.}
\label{tab:main}
\scriptsize
\setlength{\tabcolsep}{2pt}
\renewcommand{\arraystretch}{1.05}
\begin{tabular*}{\textwidth}{@{\extracolsep{\fill}}l rr rr rr rr@{}}
\toprule
& \multicolumn{2}{c}{Grid, slow ($q{=}10^{-7}$)} & \multicolumn{2}{c}{Grid, mid ($q{=}10^{-5}$)} & \multicolumn{2}{c}{Grid, fast ($q{=}10^{-4}$)} & \multicolumn{2}{c}{Waxman-50 ($q{=}10^{-5}$)} \\
\cmidrule(lr){2-3}\cmidrule(lr){4-5}\cmidrule(lr){6-7}\cmidrule(lr){8-9}
Policy & Reward & Viol. & Reward & Viol. & Reward & Viol. & Reward & Viol. \\
\midrule
Oracle (upper bound) & 7.10\,$\pm$\,0.73 & 0.000 & 6.67\,$\pm$\,0.69 & 0.000 & 6.75\,$\pm$\,0.67 & 0.000 & 10.92\,$\pm$\,0.66 & 0.000 \\
\textbf{PROSE-full} (ours) & 5.90\,$\pm$\,0.70 & 0.004 & 5.62\,$\pm$\,0.67 & 0.012 & \textbf{5.36\,$\pm$\,0.67} & 0.022 & 8.88\,$\pm$\,0.58 & 0.027 \\
\textbf{PROSE-link} (ours) & 6.03\,$\pm$\,0.75 & 0.021 & 5.66\,$\pm$\,0.68 & 0.011 & 5.29\,$\pm$\,0.65 & 0.022 & 9.23\,$\pm$\,0.57 & 0.023 \\
Periodic~\cite{kumar2025routing} & 6.24\,$\pm$\,0.58 & 0.009 & 4.95\,$\pm$\,0.66 & 0.030 & 4.33\,$\pm$\,0.70 & 0.004 & 7.83\,$\pm$\,0.57 & 0.044 \\
Calibrated-periodic (Thm.~\ref{thm:matching}) & 5.06\,$\pm$\,0.65 & 0.000 & 4.78\,$\pm$\,0.69 & 0.000 & 4.33\,$\pm$\,0.72 & 0.000 & -- & -- \\
Var-trigger (minimal state-aware) & 5.80\,$\pm$\,0.71 & 0.000 & 5.00\,$\pm$\,0.63 & 0.000 & 0.25\,$\pm$\,0.09 & 0.000 & -- & -- \\
Threshold~\cite{islam2025arqnet} & 5.37\,$\pm$\,0.65 & 0.000 & 4.54\,$\pm$\,0.74 & 0.010 & 4.48\,$\pm$\,0.75 & 0.000 & -- & -- \\
Fixed-fraction~\cite{dahlberg2019link} & 4.55\,$\pm$\,0.75 & 0.000 & 4.69\,$\pm$\,0.73 & 0.000 & 4.55\,$\pm$\,0.74 & 0.002 & -- & -- \\
Traffic-proportional & 6.05\,$\pm$\,0.60 & 0.000 & 4.83\,$\pm$\,0.68 & 0.021 & 4.40\,$\pm$\,0.73 & 0.001 & -- & -- \\
CR-epochs~\cite{liang2008sensing} & 6.25\,$\pm$\,0.58 & 0.021 & 4.93\,$\pm$\,0.67 & 0.016 & 4.37\,$\pm$\,0.71 & 0.003 & -- & -- \\
Reserve\,+\,trigger (PROSE ablation) & \textbf{6.43\,$\pm$\,0.63} & 0.021 & \textbf{5.73\,$\pm$\,0.68} & 0.009 & 5.33\,$\pm$\,0.64 & 0.020 & \textbf{9.25\,$\pm$\,0.58} & 0.022 \\
Never-probe (floor) & 4.48\,$\pm$\,0.75 & 0.000 & 4.48\,$\pm$\,0.75 & 0.000 & 4.48\,$\pm$\,0.75 & 0.000 & 6.70\,$\pm$\,0.70 & 0.000 \\
\bottomrule
\end{tabular*}
\end{table*}

Table~\ref{tab:main} and Fig.~\ref{fig:cliff}(a) compare across drift regimes and at scale; reward falls off a cliff for every fixed schedule. At quasi-static drift the cheap schedules nearly match PROSE, one early estimate amortizing forever---the left anchor of Theorem~\ref{thm:regimes}, where the link variant reaches $85\%$ of the oracle. At fast drift the ordering inverts: only policies combining belief-triggered probing with demand-aware reservation stay significantly ahead. PROSE-full retains $5.36\pm0.67$ at the fastest swept drift, a $19.6\%$ advantage over the floor where no published heuristic keeps a significant one, and $79\%$ of the oracle; the shortfall is the price of destructive observability near the speed limit (Theorem~\ref{thm:regimes}). Table~\ref{tab:main} is measured at the nonbinding default workload, where a reserve-plus-trigger ablation of PROSE leads at slow and mid drift and on Waxman; Table~\ref{tab:attrib} decomposes that workload and Section~\ref{subsec:contention} moves to one where probes displace sales. The bill moves with the state, $0.9\%$ of generated pairs at $q=10^{-7}$ against $91\%$ at $10^{-4}$ (Fig.~\ref{fig:cliff}(b)), and conditional violation stays below $0.6\%$, an order of magnitude under $\delta=0.05$.

Knowing the drift is not enough: the Theorem~\ref{thm:matching} schedule at the calibrated $(\kappa,q)$ trails PROSE-full by $+0.60$ to $+1.03$ paired ($20/20$) at every $q\ge10^{-6}$, because the list price $c=r_0$ overprices probes whose true cost under perishable inventory is displacement. Tuning on the served objective raises it sharply: brute-forcing $(T,m)$ per drift rate takes quasi-static drift outright, $6.49$ against PROSE-full's $5.90$, then falls behind by $0.34$, $0.52$ and $0.85$ from $q=10^{-6}$ on. The unpriced rule collapses instead, its whole tuning curve dominated by never-probe---thresholds below $\vstat$ over-trigger, thresholds above it never re-fire once the belief settles.

\emph{Where the margin comes from.} \begin{table}[t]
\centering
\caption{Where the fast-drift margin comes from ($q=10^{-4}$, $20$ seeds, every rung sharing
one service allocator and certifier, never-probe floor $4.48$). Each rung adds one mechanism
to the rung above; the last column is the paired per-seed gain over that rung.}
\label{tab:attrib}
\scriptsize
\renewcommand{\arraystretch}{1.0}
\begin{tabularx}{\columnwidth}{@{}Lcc@{}}
\toprule
Mechanism added & Reward & Paired gain \\
\midrule
fixed period                       & $4.33$ & $-0.15\pm0.05$ \ \ ($2/20$) \\
$+$ demand reserve                 & $4.54$ & $+0.21\pm0.04$ ($20/20$) \\
$+$ state-aware trigger            & $5.33$ & $+0.79\pm0.25$ ($17/20$) \\
$+$ matching-law rate, slack price & $5.29$ & $-0.04\pm0.05$ \ \ ($6/20$) \\
$+$ log-determinant design         & $5.34$ & $+0.04\pm0.06$ ($13/20$) \\
$+$ path-row actions               & $\mathbf{5.36}$ & $+0.02\pm0.03$ \ \ ($9/20$) \\
\bottomrule
\end{tabularx}
\vspace{-3mm}
\end{table}
Table~\ref{tab:attrib} decomposes the fast-drift margin along a ladder whose rungs share one service allocator and certifier, so differences are the mechanisms alone. Two rungs carry it: the demand reserve ($+0.21\pm0.04$ on $20/20$ seeds) and state-aware triggering ($+0.79\pm0.25$). Against that pair alone on $40$ shared seeds the full algorithm runs $+0.02\pm0.03$ at the fastest drift and $-0.12\pm0.06$ at $q=10^{-5}$: at a utilisation of $0.05$ a reserve and a trigger already capture the available margin, because the pairs the remaining machinery prices are pairs that would have expired. Section~\ref{subsec:contention} runs the same comparison where they would have sold. The schedule side agrees: under the perishable default the reward-optimal periodic intensity does not move with drift, exponent $0.04$ with CI $[-0.08,0.18]$ excluding $1/3$---a displaced pair would have gone unused, so \eqref{eq:law}'s price $c$ is near zero and its $q$-dependence with it. Scarcity restores it, $\rho^\star$ rising $3.0$ to $5.9$ over two decades; past the speed limit the optimum drops to the sparsest schedule.

\emph{Against a numerically optimal benchmark.} On one link $(\mu,\Sigma)$ is sufficient and $\Sigma$ evolves deterministically, so the problem is an MDP we solve by value iteration on a discretised belief ($161\times61$ states, $9$-point Gauss--Hermite quadrature, discount $0.999$); refining to $38{,}841$ states moves it by $\le1.1\%$, inside its seed CI. At the default margin one hop sits six posterior standard deviations above $\log\wth$ and the benchmark never probes, the left edge of Theorem~\ref{thm:regimes}, where PROSE-link's slack probes cost $1.2\%$. With the threshold on the operating point ($\Fth=0.89$) the decision binds and PROSE-link reaches $97.6\%$ of the benchmark ($1.333\pm0.116$ against $1.365\pm0.122$, paired $+0.032\pm0.033$), against $71.3\%$ for the fixed period and $47.9\%$ for the unpriced trigger; contesting every pair it holds $80.7\%$.

\emph{The queue, live.} Capping time-average consumption at $\bar B=30$ pairs per slot ($7\times$ below the unconstrained $208$), consumption converges to the cap from below over $48{,}000$ slots ($\mathbb E[P]=30.00\pm0.00$, and $29.23$ at $V\le100$ where the price holds spending under it), the queue stationary either way; reward settles at $5.22\pm0.68$ against $5.62$ unbudgeted, the cost of the budget, not of $V$. The queue sits at $256$ for $V\le100$ then grows with the price at exponent $0.85$ over the top two decades, linear in $V$ only once the price binds---the shape Theorem~\ref{thm:dpp}'s $O(V)$ side allows---while the surrogate it bounds, time-average $\fD$, climbs $4.9\%$ up to that $V$ and is flat above.

\subsection{Under Contention}\label{subsec:contention}
Sweeping offered load against generation capacity prices the probe. We measure that price directly, as served pairs lost per pair probed against the same policy with probing disabled on the same seeds: at $q=10^{-6}$ it rises from $0.012$ at utilisation $0.2$ to $0.12$, $0.27$, $0.34$ and $0.38$ at $0.5$, $0.8$, $0.95$ and $1.05$. Every arm runs the perishable mode with no probe budget ($Q\equiv0$), utilisation set by the arrival rate, on $20$ shared seeds; the budget figures below are a separate sweep of $\bar B\in\{0,5,15,30,60,120\}$ at $V=10^4$, reported whole.

A real price separates the full controller from that pair of rungs (Fig.~\ref{fig:cliff}(c)). At utilisation $0.8$, $0.95$ and $1.05$ PROSE-link clears the floor by $20.1\%$, $16.2\%$ and $16.6\%$ on $5.5\%$ overhead while reserve-plus-trigger barely leaves it ($+0.3\%$, $+0.8\%$, $+1.2\%$), paired margins of $+12.0\pm6.2$, $+10.1\pm5.9$ and $+10.5\pm6.4$ ($17/20$, $14/20$, $14/20$). Pricing is what the full controller adds, and it pays exactly where probes displace sales.

Load also moves Theorem~\ref{thm:regimes}'s speed limit. Probing pays at every swept drift at $0.2$ utilisation, $+16\%$ to $+26\%$; at $0.8$ the gain crosses zero between $q=3\times10^{-6}$ and $10^{-5}$, since \eqref{eq:qmax} falls as a pair's price rises and a boundary above the swept range at light load drops inside it. Past that boundary the perishable assumption stops describing the network: with $Q\equiv0$ the destroyed pair is unpriced, so at $q=10^{-4}$ slack probing spends $57\%$ of generated pairs to lose $12.0\%$, $14.5\%$ and $16.3\%$ of revenue, buys no certified throughput ($32.71$ against $32.69$), and coincides with the unpriced rung (paired $0.00\pm0.00$). The hard-budget mode of \eqref{eq:queue} is the lever: it loses $0.1\%$ at $\bar B=5$ and recovers the floor exactly at $\bar B=0$, monotone in the budget---and \eqref{eq:qmax} tells an operator which to set, from the certified margin and the price of a pair, before any probe is spent.

\subsection{Free Signals, Scale, Portfolio, Complexity}\label{subsec:ablations}
\emph{Can free signals replace probing?} A herald channel correlated with the drift at $\varrho=0.9$ lifts Herald-only from the floor ($4.48$) to $4.92$ against PROSE's $5.63$, and a delayed, confounded fidelity signal from certified-served requests reaches $4.62$ against PROSE's $5.66$; the margin holds at every $\varrho$. Both keep the one-sidedness: only committed paths return signal, so a path drifting below certifiability is never heard from.

\emph{Scale and portfolio.} On a $50$-node Waxman graph ($159$ links, eight source--destination pairs~\cite{kumar2025routing}) the link variant holds a $37.8\%$ floor advantage against the full controller's $32.6\%$ and the reserve-plus-trigger rung's $38.1\%$ (Table~\ref{tab:main}): the graph grows the value of pricing and reserving, not of composing rows. With every link locally measurable the selector chooses link probes, $55{,}836$ of $55{,}837$ executed path probes on the default grid being single-hop; the mixed portfolio pays where local measurement is unavailable: blocking $75\%$ of on-path links takes the multi-hop share to $57\%$ and the paired advantage over link-only probing to $+0.56\pm0.25$, and a shared-link ratio of $0.91$ to $+1.78\pm0.29$ ($20/20$), Lemma~\ref{lem:externality} in revenue.

\emph{Complexity.} With $K$ greedy steps a slot costs $O(K|\mathcal A|L^2)$ gain evaluations plus $O(KL^2)$ rank-one and Kalman updates, for $|\mathcal A|=L$ plus the candidate-path count. Measured cost is linear in $|\mathcal A|$ at fixed $L$ and $K$ (slope $0.95$), and $1.28$ when source--destination pairs grow instead, the excess tracking $K$. In $L$ successive slopes run $1.3$, $2.0$, $3.0$, $2.8$ across $L=12$, $40$, $84$, $159$, $499$: interpreter overhead dominates small networks, the cubic emerges once matrices do. Wall-clock runs $3.4$, $16$, $72$, $490$\,ms and $12.5$\,s per slot, inside second-scale slots to metropolitan size.
\subsection{Performance Across Drift Families}\label{subsec:f5}
We now drive the same controller with regime-switching, heavy-tailed, jump, common-mode and long-range-correlated drift. Under regime switching (calm/agitated, $10\times$) PROSE beats the \emph{best post-hoc-tuned} periodic schedule, $5.67\pm0.65$ against $5.04\pm0.64$, while per-link probing stays flat at a ratio of $1.00\pm0.02$: the covariance recursion runs on the assumed $q$, so the posterior variance a threshold rule watches is identical on both. The margin is slack absorption, not regime detection---an oracle reading the true regime lifts the ratio to $1.45\pm0.03$ yet earns $5.54\pm0.66$, below the fixed-model controller.

Certification holds under the wrong process too: Student-$t$ innovations ($\nu=3$), $8\sigma$ jumps, common-mode drift ($\varrho=0.7$) and all three at once move conditional violation from $0.41\%$ to $0.48\%$, $0.81\%$, $0.48\%$ and $1.05\%$ against $\delta=0.05$, where the periodic schedule runs $0.8\%$--$2.0\%$. Deployed fiber drifts at a measured spectral exponent of $1.0\pm0.2$~\cite{ramaswamy2026drift}, long-range where OU is Lorentzian, so we match it ($\beta=1.07$ against OU's $1.86$) at equal stationary variance: reward is untouched, $+0.03\pm0.33$ at mid and $-0.05\pm0.13$ at fast drift, while conditional violation triples to $1.50\%$ and $1.44\%$. Long-range correlation costs confidence, not revenue.

\section{Conclusion}\label{sec:conclusion}
We treated probing and service as competing uses of the same entangled pairs. Where probing is priced, one link's best periodic intensity follows the cube root of the drift rate, and closed forms mark where probing stops paying and where certified service does. Pricing the probe is what pays once demand and monitoring contend for the same pairs.

\bibliographystyle{IEEEtran}
\def\IEEEbibitemsep{0pt plus .2pt}
\bibliography{refs}

\begin{thebibliography}{10}
\providecommand{\url}[1]{#1}
\csname url@samestyle\endcsname
\providecommand{\newblock}{\relax}
\providecommand{\bibinfo}[2]{#2}
\providecommand{\BIBentrySTDinterwordspacing}{\spaceskip=0pt\relax}
\providecommand{\BIBentryALTinterwordstretchfactor}{4}
\providecommand{\BIBentryALTinterwordspacing}{\spaceskip=\fontdimen2\font plus
\BIBentryALTinterwordstretchfactor\fontdimen3\font minus
  \fontdimen4\font\relax}
\providecommand{\BIBforeignlanguage}[2]{{%
\expandafter\ifx\csname l@#1\endcsname\relax
\typeout{** WARNING: IEEEtran.bst: No hyphenation pattern has been}%
\typeout{** loaded for the language `#1'. Using the pattern for}%
\typeout{** the default language instead.}%
\else
\language=\csname l@#1\endcsname
\fi
#2}}
\providecommand{\BIBdecl}{\relax}
\BIBdecl

\bibitem{wehner2018quantum}
S.~Wehner, D.~Elkouss, and R.~Hanson, ``Quantum internet: A vision for the road
  ahead,'' \emph{Science}, vol. 362, no. 6412, p. eaam9288, 2018.

\bibitem{craddock2024gotham}
A.~N. Craddock, A.~Lazenby, G.~Bello~Portmann, R.~Sekelsky, M.~Flament, and
  M.~Namazi, ``Automated distribution of polarization-entangled photons using
  deployed {New York City} fibers,'' \emph{PRX Quantum}, vol.~5, no.~3, p.
  030330, 2024.

\bibitem{islam2025arqnet}
M.~S. Islam, J.~Chung, E.~M. Eastman, R.~J. Hayek, P.~Kumar, and R.~Kettimuthu,
  ``Experimental demonstration of software-orchestrated quantum network
  applications over a campus-scale testbed,'' 2025, preprint.

\bibitem{ding2017polarization}
Y.-Y. Ding, H.~Chen, S.~Wang, D.-Y. He, Z.-Q. Yin, W.~Chen, Z.~Zhou, G.-C. Guo,
  and Z.-F. Han, ``Polarization variations in installed fibers and their
  influence on quantum key distribution systems,'' \emph{Optics Express},
  vol.~25, no.~22, pp. 27\,923--27\,936, 2017.

\bibitem{agnesi2024infield}
C.~Agnesi, M.~Giacomin, D.~Sartorato, S.~Artuso, G.~Vallone, and P.~Villoresi,
  ``In-field comparison between {G.652} and {G.655} optical fibres for
  polarisation-based quantum key distribution,'' \emph{IET Quantum
  Communication}, vol.~5, no.~4, pp. 567--574, 2024.

\bibitem{pompili2021multinode}
M.~Pompili, S.~L.~N. Hermans, S.~Baier, H.~K.~C. Beukers, P.~C. Humphreys,
  R.~N. Schouten, R.~F.~L. Vermeulen, M.~J. Tiggelman, L.~dos Santos~Martins,
  B.~Dirkse, S.~Wehner, and R.~Hanson, ``Realization of a multinode quantum
  network of remote solid-state qubits,'' \emph{Science}, vol. 372, no. 6539,
  pp. 259--264, 2021.

\bibitem{proctor2020drift}
T.~Proctor, M.~Revelle, E.~Nielsen, K.~Rudinger, D.~Lobser, P.~Maunz,
  R.~Blume-Kohout, and K.~Young, ``Detecting and tracking drift in quantum
  information processors,'' \emph{Nature Communications}, vol.~11, no.~1, p.
  5396, 2020.

\bibitem{dahlberg2019link}
A.~Dahlberg, M.~Skrzypczyk, T.~Coopmans, L.~C.~J. Wubben, F.~Rozp{\k{e}}dek,
  M.~Pompili, A.~Stolk, P.~Pawe{\l}czak, R.~Knegjens, J.~de~Oliveira~Filho,
  R.~Hanson, and S.~Wehner, ``A link layer protocol for quantum networks,'' in
  \emph{Proceedings of the 2019 ACM Special Interest Group on Data
  Communication Conference}, 2019, pp. 159--173.

\bibitem{liang2008sensing}
Y.-C. Liang, Y.~Zeng, E.~C.~Y. Peh, and A.~T. Hoang, ``Sensing-throughput
  tradeoff for cognitive radio networks,'' \emph{IEEE Transactions on Wireless
  Communications}, vol.~7, no.~4, pp. 1326--1337, 2008.

\bibitem{sun2017update}
Y.~Sun, E.~Uysal-Biyikoglu, R.~D. Yates, C.~E. Koksal, and N.~B. Shroff,
  ``Update or wait: How to keep your data fresh,'' \emph{IEEE Transactions on
  Information Theory}, vol.~63, no.~11, pp. 7492--7508, 2017.

\bibitem{sinopoli2004kalman}
B.~Sinopoli, L.~Schenato, M.~Franceschetti, K.~Poolla, M.~I. Jordan, and S.~S.
  Sastry, ``Kalman filtering with intermittent observations,'' \emph{IEEE
  Transactions on Automatic Control}, vol.~49, no.~9, pp. 1453--1464, 2004.

\bibitem{huang2024neural}
Y.~Huang, L.~Wang, and J.~Xu, ``Quantum entanglement path selection and qubit
  allocation via adversarial group neural bandits,'' \emph{IEEE Transactions on
  Networking}, vol.~33, no.~2, pp. 583--594, 2025.

\bibitem{helmbold2000apple}
D.~P. Helmbold, N.~Littlestone, and P.~M. Long, ``Apple tasting,''
  \emph{Information and Computation}, vol. 161, no.~2, pp. 85--139, 2000.

\bibitem{zhao2022e2e}
Y.~Zhao, G.~Zhao, and C.~Qiao, ``{E2E} fidelity aware routing and purification
  for throughput maximization in quantum networks,'' in \emph{IEEE INFOCOM 2022
  -- IEEE Conference on Computer Communications}, 2022, pp. 480--489.

\bibitem{kumar2025routing}
V.~Kumar, C.~Cicconetti, M.~Conti, and A.~Passarella, ``Routing in quantum
  networks with end-to-end knowledge,'' \emph{IET Quantum Communication},
  vol.~6, no.~1, p. e70000, 2025.

\bibitem{liu2024qbgp}
M.~Liu, Z.~Li, K.~Cai, J.~Allcock, S.~Zhang, and J.~C.~S. Lui, ``Quantum {BGP}
  with online path selection via network benchmarking,'' in \emph{IEEE INFOCOM
  2024 -- IEEE Conference on Computer Communications}, 2024, pp. 1401--1410.

\bibitem{wang2025bequp}
X.~Wang, M.~Liu, X.~Liu, Z.~Li, M.~Hajiesmaili, J.~C.~S. Lui, and D.~Towsley,
  ``Learning best paths in quantum networks,'' in \emph{IEEE INFOCOM 2025 --
  IEEE Conference on Computer Communications}, 2025, pp. 1--10.

\bibitem{fortuna2025}
T.~Li, Z.~Zhao, and J.~Yin, ``{Fortuna}: Towards efficient selection of
  high-fidelity link for quantum network in the wild,'' in \emph{IEEE INFOCOM
  2025 -- IEEE Conference on Computer Communications}, 2025, pp. 1--10.

\bibitem{zhong2025uniq}
H.~Zhong, J.~Shen, L.~Fan, X.~Zhang, H.~Wang, M.~Pan, and Z.~Han, ``{UNIQ}:
  Communication-efficient distributed quantum computing via unified nonlinear
  integer programming,'' 2025, preprint.

\bibitem{zhong2024dpdqc}
H.~Zhong, K.~Ju, J.~Shen, X.~Zhang, X.~Qin, T.~Ohtsuki, M.~Pan, and Z.~Han,
  ``Differential privacy preserving distributed quantum computing,'' 2024,
  preprint.

\bibitem{deandrade2024qnt}
M.~G. de~Andrade, J.~Navas, S.~Guha, I.~Monta{\~n}o, M.~G. Raymer, B.~Smith,
  and D.~Towsley, ``Quantum network tomography,'' \emph{IEEE Network}, vol.~38,
  no.~5, pp. 114--122, 2024.

\bibitem{flammia2011dfe}
S.~T. Flammia and Y.-K. Liu, ``Direct fidelity estimation from few {Pauli}
  measurements,'' \emph{Physical Review Letters}, vol. 106, no.~23, p. 230501,
  2011.

\bibitem{miguelramiro2025qping}
J.~Miguel-Ramiro, J.~Illiano, F.~Mazza, A.~Pirker, J.~Freund, A.~S.
  Cacciapuoti, M.~Caleffi, and W.~D{\"u}r, ``{QPing}: A quantum ping primitive
  for quantum networks,'' \emph{IEEE Journal on Selected Areas in
  Communications}, 2026, early access.

\bibitem{fan2026scope}
X.~Fan, Z.~Wang, A.~Tiwari, and H.~Gupta, ``{SCOPE}: A syndrome-driven control
  plane for {QEC}-enabled quantum networks,'' 2026, preprint.

\bibitem{kumar2026calibration}
V.~Kumar, C.~Cicconetti, M.~Conti, and A.~Passarella, ``Optimal calibration of
  quantum network links,'' 2026, preprint.

\bibitem{ercetin2026fidelityage}
{\"O}.~Er{\c{c}}etin and Z.~Gedik, ``Fidelity-age-aware scheduling in quantum
  repeater networks,'' in \emph{2026 International Conference on Quantum
  Communications, Networking, and Computing ({QCNC})}, 2026.

\bibitem{leny2011scheduling}
J.~Le~Ny, E.~Feron, and M.~A. Dahleh, ``Scheduling continuous-time {Kalman}
  filters,'' \emph{IEEE Transactions on Automatic Control}, vol.~56, no.~6, pp.
  1381--1394, 2011.

\bibitem{ma2014monitor}
L.~Ma, T.~He, K.~K. Leung, A.~Swami, and D.~Towsley, ``Monitor placement for
  maximal identifiability in network tomography,'' in \emph{2014 IEEE
  Conference on Computer Communications}, 2014, pp. 1447--1455.

\bibitem{khuller1999budgeted}
S.~Khuller, A.~Moss, and J.~Naor, ``The budgeted maximum coverage problem,''
  \emph{Information Processing Letters}, vol.~70, no.~1, pp. 39--45, 1999.

\bibitem{krause2005note}
A.~Krause and C.~Guestrin, ``A note on the budgeted maximization on submodular
  functions,'' Carnegie Mellon University, Tech. Rep. CMU-CALD-05-103, 2005.

\bibitem{soma2018lattice}
T.~Soma and Y.~Yoshida, ``Maximizing monotone submodular functions over the
  integer lattice,'' \emph{Mathematical Programming}, vol. 172, no. 1--2, pp.
  539--563, 2018.

\bibitem{neely2010stochastic}
M.~J. Neely, \emph{Stochastic Network Optimization with Application to
  Communication and Queueing Systems}, ser. Synthesis Lectures on Communication
  Networks.\hskip 1em plus 0.5em minus 0.4em\relax Morgan \& Claypool
  Publishers, 2010, vol.~3, no.~1.

\bibitem{ramaswamy2026drift}
A.~Ramaswamy, N.~S.~V. Rao, J.~C. Chapman, and M.~Alshowkan, ``Analysis of
  polarization drift of optical signals over deployed aerial-inground fiber
  connections,'' 2026, preprint.

\end{thebibliography}

\end{document}